\documentclass[journal]{IEEEtran}
\IEEEoverridecommandlockouts

\usepackage{setspace}
\usepackage{amsmath,amssymb}
\usepackage{graphicx}
\usepackage{placeins}

\usepackage{array} % needed for \newcolumntype
\usepackage{tabularx} % flexible column widths
\usepackage{threeparttable} % table notes inside width
\usepackage{enumitem} % tight itemize environments

\usepackage{url}
\usepackage{cite}
\usepackage[hidelinks]{hyperref}

\usepackage[normalem]{ulem}
\usepackage{subcaption}
\usepackage{dblfloatfix} 

\usepackage{tikz}
\usetikzlibrary{arrows.meta,positioning,fit,calc,decorations.pathmorphing}
\usetikzlibrary{arrows.meta, positioning, shapes.geometric}

\usepackage[noend]{algpseudocode}
\usepackage{algorithm}
\algrenewcommand\algorithmiccomment[1]{\hfill{\footnotesize$\triangleright$~#1}}

\usepackage{xcolor}

\newcolumntype{L}[1]{>{\raggedright\arraybackslash}p{#1}}

\newlist{tightitem}{itemize}{1}
\setlist[tightitem]{leftmargin=*, itemsep=1pt, topsep=1pt, parsep=0pt, partopsep=0pt}


\allowdisplaybreaks[2]
\title{Movable Antenna-Enabled Multistatic ISAC under Sensing-Directed Jamming}

\author{Aya~El~Bokhary,
Ali~Amhaz,
Sanaa~Sharafeddine,
and~Chadi~Assi%
\thanks{This work was supported by the University Research Board
(Grant number: 104632) at the American University of Beirut (AUB).}
\thanks{A. El Bokhary and S. Sharafeddine are with the American
University of Beirut, Beirut 1107 2020, Lebanon.}%
\thanks{A. Amhaz and C. Assi are with Concordia University,
Montreal, Quebec, H3G 1M8, Canada.}}
\begin{document}
\maketitle
\thispagestyle{empty}
\pagestyle{empty}

\begin{abstract}
Integrated sensing and communication (ISAC) has emerged as a key enabling technology for future 6G networks. However, despite significant progress in ISAC system design, the robustness of the sensing function under malicious interference remains largely unexplored. This paper proposes a jamming-aware multistatic ISAC framework equipped with movable antennas (MAs) to enhance sensing performance under sensing-directed jamming attacks. A multi-antenna transmitting base station, equipped with MAs, simultaneously serves communication users and probes a sensing target, while multiple spatially distributed receiver base stations (Rx-BSs), also equipped with MAs, collect the reflected echoes for centralized fusion. To this end, we formulate an optimization problem that maximizes the fused echo signal-to-interference-plus-noise ratio (SINR) subject to transmit power and user quality-of-service constraints. To solve the resulting high-dimensional non-convex optimization problem, a gradient-based meta-learning (GML) framework is proposed to jointly optimize the beamforming vectors and antenna positions. Simulation results demonstrate that the proposed MA-enabled architecture can more than double the echo SINR (up to $2.23\times$) compared with conventional fixed-position antenna (FPA) architectures, while remaining robust to sensing-directed jamming and retaining up to 99\% of its no-jamming performance under severe interference conditions. Moreover, the proposed GML approach achieves close-to-optimal sensing performance (up to 91.5\% of the optimal) while reducing the optimization runtime by up to $7\times$. The proposed MA-enabled framework is further benchmarked against conventional FPA architectures, confirming the benefits of antenna mobility in improving sensing performance and mitigating jamming interference. These results demonstrate the potential of combining multistatic sensing, antenna mobility, and learning-based optimization to improve sensing performance in ISAC deployments in adversarial wireless environments.
\end{abstract}


\section{Introduction}

Integrated sensing and communication (ISAC) has become a core component of next-generation (6G) wireless networks by integrating communication and environmental sensing within a shared infrastructure \cite{perceptive_networks,perceptive_networks_2}. This enables wireless networks to simultaneously provide communication and sensing services, including localization, tracking, and environmental awareness.

Embedding sensing capabilities into wireless networks allows many applications including autonomous mobility, public safety, and infrastructure monitoring, all while reducing the need for separate sensing and communication infrastructures \cite{Joint_Radar_and_Communication_Design, perceptive_networks_3}. However, unifying these two functions introduces fundamental design challenges. Communication systems typically prioritize throughput and spectral efficiency, whereas sensing systems focus on detection and estimation accuracy. This trade-off has motivated a substantial body of work on jointly optimizing waveform and beamforming design to balance both functions \cite{intensive_Survey,CellFree_ISAC_MIMO_Systems}. These advances in resource sharing and joint optimization position ISAC as a key technology for 6G networks that not only connect users, but also perceive and interpret their surroundings in real time. 

Despite these advances, ISAC systems remain vulnerable to jamming due to their reliance on broadcast transmissions and reflected echoes, and existing security research has primarily focused on communication secrecy, leaving the sensing function comparatively unprotected against sensing-directed jamming \cite{Robust_Secure_Transmission_for_IRS_Assisted_UAV_ISAC_Networks}. Among the emerging technologies for future wireless networks, movable antennas (MAs) have recently emerged as a promising solution to address this challenge. By enabling antenna elements to reposition within predefined regions at the transmitter and/or receiver rather than relying solely on beamforming over a fixed array geometry, MAs provide an additional spatial degree of freedom, commonly modeled through field-response-based channels that depend on the antenna position vector \cite{zhu2024ma_overview,zhu2025ma_tutorial,zhu2024ma_modeling}. Under multipath propagation, even small antenna movements can alter the phase relationships among propagation paths, enabling constructive combination for desired signals and destructive combination for interference \cite{zhu2024ma_modeling,zhu2025ma_tutorial}. In a malicious setting, this can be exploited to suppress jamming interference and create opportunities to improve robustness against fading and interference.

From a hardware perspective, MAs can be implemented using mechanical repositioning mechanisms (motors or rails), micro-electromechanical systems, fluid antenna systems, or hybrid/reconfigurable sub-array architectures such as sliding or rotatable elements \cite{wong2023fas_preliminaries,ning2025ma_architecture}. Furthermore, experimental studies have demonstrated the feasibility of MAs in real wireless environments \cite{practical_MAs}. For ISAC systems, MAs are particularly well-suited because antenna positions become additional optimization variables that can be jointly designed with beamforming and sensing strategies to improve system performance \cite{li2025ma_isac_overview}.

In summary, MAs are promising because they provide additional spatial degrees of freedom that can simultaneously improve the received signal, suppress interference, and enable more flexible beamforming in both point-to-point and multiuser systems \cite{zhu2024ma_overview,zhu2024ma_multiuser}. Existing studies have shown that MAs can achieve substantial spectral-efficiency and interference-management gains by dynamically repositioning antennas to maximize desired signal strength while minimizing inter-user interference, effectively enhancing the SINR without requiring additional transmit power \cite{sum_rate_max,zhu2024ma_multiuser}. Motivated by these properties, this work exploits MAs to enhance sensing robustness against sensing-directed jamming in a multistatic ISAC architecture.

\subsection{Literature Review}

\subsubsection{Multistatic Sensing in ISAC}

Early ISAC prototypes are largely monostatic or bistatic, relying on one or two sensing receivers \cite{intensive_Survey,multistatic_isac}, which limits spatial diversity and degrades performance under blockage, unfavorable target geometry, or interference. Multistatic ISAC addresses this by fusing observations from multiple distributed receivers \cite{10759667}. Recent work highlights this, for example, Wang \textit{et al.} \cite{Wang} proposed a macro–micro cell cooperation framework in which processing echoes from multiple micro-cell receivers improves positioning accuracy. At a larger scale, \cite{multistatic_isac} showed that multi-BS cooperative sensing enhances detection and tracking through distributed fusion, while Wei \textit{et al.} \cite{wei2023symbol} demonstrated the sensing benefits of cooperative fusion across multiple base stations. In a related direction, Lu \textit{et al.} \cite{lu2024integrated} employed multiple cooperating base stations to improve unmanned aerial vehicle detection accuracy, further demonstrating the sensing benefits of multistatic cooperation beyond target localization and tracking. Collectively, these works highlight the potential of multistatic ISAC to improve sensing coverage and reliability against line-of-sight blockage and multipath fading. Overall, multistatic ISAC remains significantly less explored than conventional monostatic architectures, motivating its adoption in this work.

%Although distributed sensing architectures introduce additional synchronization and fusion requirements \cite{ISAC_challenges}, recent studies have demonstrated their practical feasibility \cite{deployment1,deployment3}.

\subsubsection{Jamming and Security in ISAC}

Most ISAC security research targets communication-side threats such as eavesdropping, through physical-layer security techniques, including secure transmission design, distributed beamforming, and interference management strategies \cite{Robust_Secure_Transmission_for_IRS_Assisted_UAV_ISAC_Networks,Secure_Cell_Free_ISAC_in_Presence_of_Information_and_Sensing_Eavesdroppers,zhao2025rsma}. Anti-jamming countermeasures follow the same trend, focusing on communication reliability rather than sensing. For example, joint optimization of transmit waveforms and receive filtering has been proposed to suppress multiuser interference \cite{Joint_Transmit_Waveform_and_Receive_Filter_Design_for_ISAC_System_With_Jamming}. Furthermore, orbital angular momentum (OAM)-based signaling has also been explored as an anti-jamming technique. By transmitting information across multiple OAM modes, the impact of jamming can be reduced, improving communication robustness and achievable sum rate \cite{Antijamming_OAM}.

Sensing-directed attacks are only beginning to be studied. Shui et al. demonstrate that a malicious reconfigurable intelligent surface (RIS) can spoof echo characteristics, such as Doppler, delay, and angle, to deceive sensing \cite{sensingsafetyanalysisvehicular}. In parallel, Wang et al. explore distributed Reconfigurable Intelligent Metasurface Antennas to enhance the quality of received signals under jamming that is directed at the sensing channel \cite{antijamming_sensing_distributed_reconfigurable}. Moreover, \cite{elbokhary} proposes a multistatic ISAC framework to improve robustness but it relies exclusively on fixed-position antennas. All these efforts emphasize that attacks on the sensing aspect of an ISAC system are becoming a relevant threat model, and that early countermeasures, while promising, have yet to exploit antenna mobility as an additional line of defense. To address this gap, we propose a an architecture explicitly designed to counter sensing-directed jamming.

\subsubsection{Movable Antennas in ISAC}
MAs introduce antenna position as a controllable variable, which enables dynamic channel reconfiguration beyond the limitations of fixed arrays. This recognizes them as a key enabler of flexible beamforming and enhanced overall system performance \cite{li2025ma_isac_overview}. Early works focus on sensing-centric optimization, with \cite{chen_antenna_position,CRB_min} using Cramér–Rao bound (CRB) minimization to jointly optimize beamforming and antenna positions and significantly improving sensing accuracy.

Building on this, subsequent studies move toward a more integrated design, where sensing and communication are jointly optimized. In particular, \cite{MA_enabled_ISAC} adopt a weighted rate--sensing mutual information objective, showing that MAs can achieve substantial gains over fixed arrays. At a larger scale, work such as \cite{clutter2} extends MA deployment to multistatic setups, and demonstrates that jointly optimizing antenna positions can yield system-level gains in communication performance. Beyond these designs, MAs have also been combined with RIS to enhance sensing performance and physical-layer security. Specifically, \cite{secure_IRS_ISAC} jointly optimize antenna position and beamforming for an MA-enabled secure IRS-ISAC network, improving the secrecy rate while preserving sensing accuracy. Likewise, \cite{secure_IRS_ISAC_2} propose an MA-aided scheme for RIS-ISAC systems, showing that antenna mobility can be jointly exploited with reconfigurable surfaces to suppress eavesdropping without compromising radar performance.These studies further illustrate the versatility of MAs, motivating their use against malicious threats such as the jamming considered in this work.

%Beyond these designs, MAs have also been combined with RIS to jointly enhance secrecy performance while preserving sensing accuracy \cite{secure_IRS_ISAC,secure_IRS_ISAC_2}. 

\subsubsection{Meta-Learning as an Optimization Framework in ISAC}
Meta-learning is emerging in ISAC for its ability to adapt rapidly to unseen environments without extensive retraining \cite{Meta_Learning_in_Neural_Networks_Survey}, typically through a bi-level scheme in which an outer loop learns transferable meta-parameters and an inner loop performs fast task-specific adaptation. Recent studies have demonstrated its effectiveness in solving complex optimization problems that are computationally challenging for conventional approaches \cite{Metalearning_Based_Alternating_Minimization_Algorithm_for_Nonconvex_Optimization}. Among existing methods, gradient-based meta-learning (GML) is attractive because it leverages gradient information to learn adaptive update rules rather than relying on fixed-step sizes or  manually designed update rules \cite{Meta_Learning_in_Neural_Networks_Survey}. GML has been applied successfully to beamforming adaptation and channel estimation under dynamic wireless environments highlighting its potential in next-generation wireless systems. For instance, Yuan \textit{et al.} \cite{Transfer_Learning_and_Meta_Learning_Based_Fast_Downlink_Beamforming_Adaptation} combine transfer learning with meta-learning to enable fast downlink beamforming adaptation, allowing the beamformer to adjust to new channel realizations using only a handful of gradient updates. Similarly, Mao \textit{et al.} \cite{RoemNet_Robust_meta_learning_based_channel_estimation_in_OFDM_systems} propose RoemNet, a meta-learning-based channel estimator that remains robust to varying channel statistics.

Despite this progress, most ISAC studies assume ideal conditions and rarely combine clutter, imperfect CSI, and adversarial interference together. Furthermore, the potential of MAs for countering sensing-directed jamming remains largely unexplored, motivating the proposed work. To the best of our knowledge, no prior work has investigated MA-enabled multistatic ISAC architectures for mitigating sensing-directed jamming. Existing multistatic ISAC studies exploit spatial diversity to improve sensing accuracy and coverage but do not consider malicious interference targeting the sensing function. Meanwhile, MA-enabled ISAC designs have so far been restricted to single-node architectures and existing jamming-aware ISAC studies rely on fixed-position antennas without exploiting antenna mobility as an additional line of defense \cite{sensingsafetyanalysisvehicular,antijamming_sensing_distributed_reconfigurable}.

To bridge this gap, this work integrates MAs at both the transmitting and receiving base stations of a multistatic ISAC architecture to jointly exploit spatial diversity and antenna-position adaptability against sensing-directed jamming, imperfect jammer CSI, and clutter. The resulting joint design of the transmit precoders, receive beamformers, and MA positions yields a highly coupled, non-convex optimization problem that is intractable for conventional solvers, motivating the meta-learning-based solution developed in this paper.

\subsection{Contributions}
In this regard, the key contributions of this paper are summarized as follows:
\begin{itemize}
\item \textbf{Jamming-aware multistatic ISAC framework:}
A multistatic ISAC architecture is proposed in which multiple distributed Rx-BSs cooperatively fuse target echoes in the presence of sensing-directed jammers, a scenario that remains largely unexplored in the ISAC literature. The impact of this jamming is quantified across receiver configurations, showing that multistatic spatial diversity provides substantial robustness gains under adversarial sensing conditions.

\item \textbf{MA-enhanced multistatic ISAC design:}
MAs are integrated at both the transmitter and receivers to introduce antenna-position adaptability, significantly improving sensing performance and jamming resilience compared with conventional fixed-position antenna (FPA) architectures.

\item \textbf{Problem formulation and meta-learning-based solution:}
The joint design of the transmit precoders, receive beamformers, and MA positions is formulated as a non-convex nonlinear optimization problem that maximizes the fused echo SINR under power, QoS, and antenna-spacing constraints, which is solved using a meta-learning-based solution
\item \textbf{Simulation results and performance analysis:}
Extensive simulations across transmit power, user rate threshold, jammer power, and number of MAs confirm that the MA-enabled aarchitecture outperforms the FPA baseline and remains robust under both perfect and imperfect jammer CSI. The proposed GML optimizer achieves up to $91.5\%$ of the fmincon benchmark's sensing performance while reducing runtime by up to $7\times$.
\end{itemize}

\section{System Model}
\label{sec:sys_model}

\subsection{Network Model} 

\begin{figure}[htbp]
  \centering
  \includegraphics[width=1\linewidth]{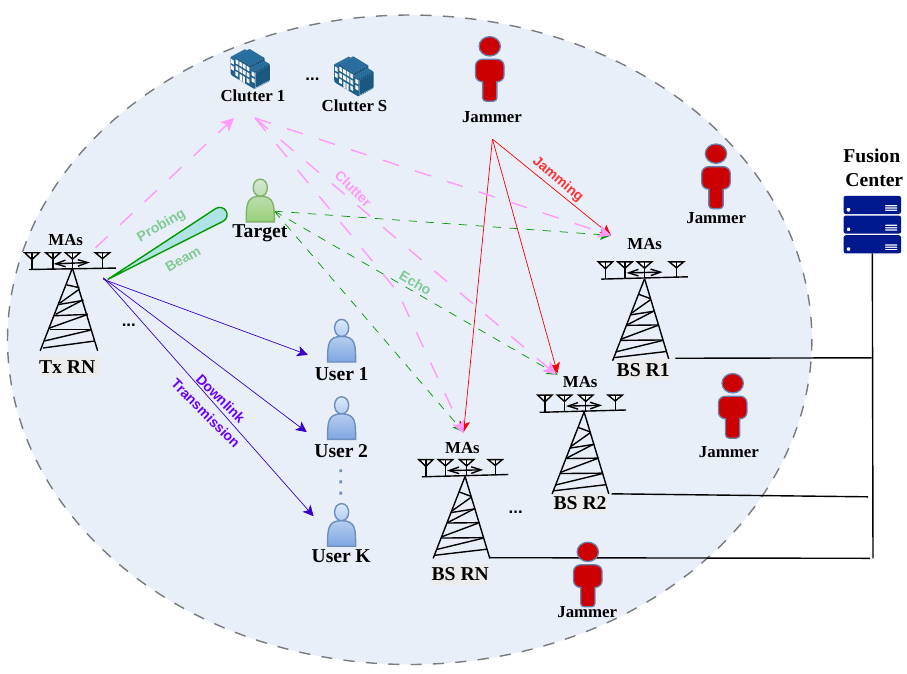}
  \caption{System model of the proposed MA-enabled multistatic ISAC framework under sensing-directed jamming.}
  \label{fig:system_MAs}
\end{figure}

We consider a downlink multistatic ISAC system where a multi-antenna transmitting base station (Tx-BS), equipped with MAs, simultaneously serves $K$ single-antenna users and senses a static target. Unlike conventional monostatic radar systems, the target echo is not collected at the Tx-BS; instead, it is received by a set of $N$ spatially distributed (Rx-BSs), also equipped with MAs,  forming a multistatic sensing architecture. The observations from all Rx-BSs are forwarded to a centralized fusion center for joint processing. As shown in Fig.~\ref{fig:system_MAs}, the Tx-BS is equipped with $M_t$ MAs (with $M_t \geq K$), while each Rx-BS is equipped with $M_r$ MAs, all capable of repositioning within predefined mobility regions to adapt to their environments. 

The system is subject to $J$ malicious jammers, each equipped with a fixed single antenna and located at $\mathbf r_{J_j}\in\mathbb{R}^2$, $j=1,\ldots,J$. Unlike conventional jammers that primarily target communication links, these jammers are designed to degrade the sensing function by transmitting jamming signals that corrupt the received target echoes. Due to their adversarial and non-cooperative nature, imperfect CSI of the jammer links is assumed. In addition, residual clutter from unintended scatterers is incorporated to capture practical propagation impairments.

Since the Tx-BS and Rx-BSs employ MAs, we adopt a field-response-based channel model in which the channel depends on the antenna positions. The Tx-BS mobility region $\mathcal{R}_{\mathrm{Tx}}$ is defined as:
\begin{equation}
\label{eq:RTx-region}
\mathcal{R}_{\mathrm{Tx}}
=
\Big\{
(x,y)\in\mathbb{R}^2 \;\Big|\;
x_{\mathrm{Tx}}^{\min} \le x \le x_{\mathrm{Tx}}^{\max},\;
y_{\mathrm{Tx}}^{\min} \le y \le y_{\mathrm{Tx}}^{\max}
\Big\},
\end{equation}

\noindent similarly, the mobility region $\mathcal{R}_n$ of Rx-BS is defined as:
\begin{equation}
\label{eq:Rn-region}
\mathcal{R}_n
=
\Big\{
(x,y)\in\mathbb{R}^2 \;\Big|\;
x_n^{\min} \le x \le x_n^{\max},\;
y_n^{\min} \le y \le y_n^{\max}
\Big\}.
\end{equation}

To ensure the validity of the model under far-field conditions, the MA regions are assumed to be sufficiently small relative to the relevant propagation distances:
\begin{equation}
\begin{aligned}
\max_{\mathbf r,\mathbf r' \in \mathcal{R}_{\mathrm{Tx}}}
\|\mathbf r-\mathbf r'\|
&\ll d_{\mathrm{Tx},T},
\\
\max_{\mathbf r,\mathbf r' \in \mathcal{R}_n}
\|\mathbf r-\mathbf r'\|
&\ll d_{T,n},\, d_{J_j,n},
\quad \forall j .
\end{aligned}
\end{equation}

Under this assumption, the angles of departure (AoD) and arrival (AoA) of the target, clutter, and jammer paths remain approximately constant within each mobility region, and consequently, the effect of antenna repositioning is captured through phase variations rather than changes in angular parameters.

\subsection{Communication Model}

Let $\mathbf r_{\mathrm{Tx}} \in \mathbb{R}^{2M_t}$ denote the stacked planar coordinates of the $M_t$ transmit MAs, given by:
\begin{align}
\mathbf r_{\mathrm{Tx}}
=
\begin{bmatrix}
x_{\mathrm{Tx},1} & y_{\mathrm{Tx},1} & \cdots &
x_{\mathrm{Tx},M_t} & y_{\mathrm{Tx},M_t}
\end{bmatrix}^{T},\;\; \mathbf r_{\mathrm{Tx}} \in \mathcal R_{\mathrm{Tx}}^{M_t}
\end{align}

The Tx-BS jointly performs communication and sensing through linear precoding, following a superposition transmission model where both functions are embedded in one transmitted signal. The baseband signal is given by:
\begin{equation}
\label{eq:tx-signal}
\mathbf x_{\mathrm{Tx}}
=
\sum_{k=1}^{K} \mathbf w_k s_k,
\end{equation}
where $\mathbf w_k \in \mathbb{C}^{M_t \times 1}$ denotes the precoder associated with user $k$, and $s_k$ is the corresponding unit-power information symbol.

The received signal at user $k$ is expressed as:
\begin{equation}
\label{eq:user-rx-multiJ-ma}
y_k
=
\mathbf h_k^{H}(\mathbf r_{\mathrm{Tx}})\mathbf x_{\mathrm{Tx}}
+
\sum_{j=1}^{J} \sqrt{P_J}\, g_{J_j,k}\, s_{J,j}
+
n_k,
\end{equation}
where $\mathbf h_k(\mathbf r_{\mathrm{Tx}})$ denotes the position-dependent downlink channel from the Tx-BS to user $k$, $g_{J_j,k}$ is the jammer-to-user channel, and $n_k \sim \mathcal{CN}(0,\sigma_k^2)$ represents the additive white Gaussian noise (AWGN).
 
Under the far-field assumption, the downlink channel between the Tx-BS and user $k$ is modeled using a field-response formulation:
\begin{equation}
\label{eq:hk-col}
\mathbf h_k(\mathbf r_{\mathrm{Tx}})
=
\Big(
\mathbf f_{c,k}^{H}
\boldsymbol{\Lambda}_{c,k}
\mathbf G_{c,k}(\mathbf r_{\mathrm{Tx}})
\Big)^{H}
\in \mathbb{C}^{M_t\times 1},
\end{equation}
where $\mathbf G_{c,k}(\mathbf r_{\mathrm{Tx}}) \in \mathbb{C}^{L_{c,k}^t\times M_t}$ denotes the transmit field-response matrix (FRM), $\mathbf f_{c,k} \in \mathbb{C}^{L_{c,k}^{r}\times 1}$ is the receive field-response vector (FRV), and $\boldsymbol{\Lambda}_{c,k} \in
\mathbb{C}^{L_{c,k}^r\times L_{c,k}^t}$ is the path-response matrix (PRM) capturing the path coupling between the transmit and receive propagation paths which entries represent the complex path-to-path coupling gains. Finally, the subscript $c$ refers to the communication link, the superscripts
$t$ and $r$ denote the quantities of the transmit and receive-sides
, respectively, and $L_{c,k}^t$ and $L_{c,k}^r$ denote the numbers of transmit and receive-side propagation paths, respectively.

For the transmit-side field response, the position-dependent phase displacement associated with the $a$-th transmit MA and the $p$-th propagation path,  is given by:
\begin{equation}
\rho^{t}_{k,p}
=
x_{\mathrm{Tx},a}\cos\theta^{t}_{k,p}\sin\phi^{t}_{k,p}
+
y_{\mathrm{Tx},a}\sin\theta^{t}_{k,p},
\end{equation}
where $a \in \{1,\ldots,M_t\}$ indexes the transmit MA, whose coordinates $(x_{\mathrm{Tx},a}, y_{\mathrm{Tx},a})$ specify its position with respect to the origin of the transmit mobility region $\mathcal{R}_{\mathrm{Tx}}$, and $p \in\{ \ldots,L_{c,k}^{\mathrm{t}}\}$.   The azimuth and elevation angles of departure of the $p$-th path are denoted as $\theta_{k,p}^t$ and $\phi_{k,p}^t$ respectively.

%\noindent yielding the transmit FRV
\noindent The transmit FRV is therefore:
\begin{equation}
\mathbf g_{c,k}
=
\begin{bmatrix}
e^{j\frac{2\pi}{\lambda}\rho^{t}_{k,1}} \\
\vdots \\
e^{j\frac{2\pi}{\lambda}\rho^{t}_{k,L^{t}_{c,k}}}
\end{bmatrix}
\in \mathbb{C}^{L^{t}_{c,k}\times 1},
\end{equation}
where $\lambda$ denotes the carrier wavelength. Stacking the FRVs across the $M_t$ transmit antennas yields
\begin{equation}
\mathbf G_{c,k}
=
\big[
\mathbf g_{c,k}(\mathbf r_{\mathrm{Tx},1}),
\ldots,
\mathbf g_{c,k}(\mathbf r_{\mathrm{Tx},M_t})
\big]
\in \mathbb{C}^{L^{t}_{c,k}\times M_t}.
\end{equation}

\noindent Similarly for the receive-side field response, the phase
associated with the $q$-th propagation path at user $k$ is given by
\begin{equation}
\rho^{r}_{k,q}
=
x_{k}\cos\theta^{r}_{k,q}\sin\phi^{r}_{k,q}
+
y_{k}\sin\theta^{r}_{k,q},
\end{equation}
where $q\in\{1,\ldots,L_{c,k}^r\}$ indexes the propagation path, $(x_k,y_k)$ specify the fixed position of user $k$ used as the phase reference, and $\theta_{k,q}^r$ and
$\phi_{k,q}^r$ denote the corresponding azimuth and elevation angles of arrival, respectively.

\noindent  Accordingly, stacking all the phase responses yields the
receive FRV:
\begin{equation}
\mathbf f_{c,k}
=
\begin{bmatrix}
e^{j\frac{2\pi}{\lambda}\rho^{r}_{k,1}} \\
\vdots \\
e^{j\frac{2\pi}{\lambda}\rho^{r}_{k,L^{r}_{c,k}}}
\end{bmatrix}
\in\mathbb{C}^{L^{r}_{c,k}\times 1},
\end{equation}

% \sout{The path coupling between the transmit and receive propagation paths is captured by the path response matrix (PRM)}
% % \sout{\begin{equation}
% % \label{eq:Lambda-comm}
% % \boldsymbol{\Lambda}_{c,k}\in\mathbb{C}^{L^{r}_{c,k}\times L^{t}_{c,k}},
% % \end{equation}}
% \sout{which entries represent the complex path-to-path coupling gains.}

The jammer-to-user channel is modeled as Rayleigh block fading with distance-based path-loss which remains constant over each transmission block and varies independently across blocks:
\begin{equation}
g_{J_j,k}
=
\sqrt{\mu_{J_j,k}}\, z_{J_j,k},
\quad
z_{J_j,k} \sim \mathcal{CN}(0,1),
\end{equation}
where the average channel power is:
\begin{equation}
\mu_{J_j,k}
=
\mu_0 d_{J_j,k}^{-\alpha}.
\end{equation}

\noindent Here, $d_{J_j,k}$ denotes the distance between jammer $j$ and user $k$, $\mu_0$ is the reference channel gain at $1$~m, $z_{J_j,k}$ represents the small-scale fading component consistent with the channel model adopted in \cite{small_scale_fading} and $\alpha$ is the path-loss exponent associated with the jamming links.

Due to the adversarial nature of the jammer, perfect CSI of its links is  unavailable. Hence, we adopt a standard channel uncertainty model widely adopted in the literature \cite{ICSI1,ICSI2} where the true channel is expressed as the sum of the estimated channel and an additive estimation error component,
\begin{equation}
\label{eq:g_true}
g_{J_j,k}
=
\hat g_{J_j,k}
+
e_{J_j,k},
\end{equation}
where $\hat g_{J_j,k}$ and $e_{J_j,k}$ denote the estimated channel and estimation error, respectively. Under minimum mean square error (MMSE) estimation, $\hat{g}_{J_j,k}$ and $e_{J_j,k}$ are uncorrelated and distributed as:
\begin{equation}
\label{eq:g_hat}
\begin{aligned}
\hat g_{J_j,k}
&\sim
\mathcal{CN}
\big(
0,
(1-\epsilon_{J_j,k})\mu_{J_j,k}
\big),
\\
e_{J_j,k}
&\sim
\mathcal{CN}
\big(
0,
\epsilon_{J_j,k}\mu_{J_j,k}
\big).
\end{aligned}
\end{equation}
Here, $\epsilon_{J_j,k}\in[0,1]$ denotes the normalized channel-estimation error variance. The case where $\epsilon_{J_j,k}=0$ corresponds to perfect CSI, meanwhile $\epsilon_{J_j,k}=1$ corresponds to a completely unreliable estimate.

The downlink SINR at user $k$ is therefore:
\begin{equation}
\resizebox{\columnwidth}{!}{$
\displaystyle
\mathrm{SINR}_k
=
\frac{
\big|\mathbf h_k^{H}(\mathbf r_{\mathrm{Tx}})\mathbf w_k\big|^2
}{
\sum_{i\neq k}
\big|\mathbf h_k^{H}(\mathbf r_{\mathrm{Tx}})\mathbf w_i\big|^2
+
\sum_{j=1}^{J} P_{J}
\left(
|\hat g_{J_j,k}|^2 + \mathbb{E}[|e_{J_j,k}|^2]
\right)
+\sigma_k^2
}
$},
\end{equation}
where the denominator accounts for multiuser interference, jamming interference under imperfect CSI, and thermal noise modeled as independent and identically distributed AWGN.

\subsection{Sensing Model}
Let $n\in\{1,\ldots,N\}$ index the Rx-BSs and let $m\in\{1,\ldots,M_r\}$ index the MAs at each Rx-BS. The position of the $m$-th MA at Rx-BS $n$ is denoted by
\begin{equation}
\mathbf r_{n,m}
=
\begin{bmatrix}
x_{n,m} & y_{n,m}
\end{bmatrix}^{T}
\in\mathcal R_n.
\end{equation}
Accordingly, the stacked position vector of all $M_r$ MAs at
Rx-BS $n$ is:
\begin{equation}
\mathbf r_n
=
\begin{bmatrix}
x_{n,1} & y_{n,1} & \cdots & x_{n,M_r} & y_{n,M_r}
\end{bmatrix}^{T}
\in\mathbb R^{2M_r},
\;\;
\mathbf r_n\in\mathcal R_n^{M_r}.
\end{equation}

We consider the cascaded echo channel observed at Rx-BS-$n$, which captures the combined effect of the Tx-BS to target and target to Rx-BS-$n$ links. The cascaded channel is modelled as: 
\begin{equation}
\label{eq:cascaded-channel}
\mathbf H_n(\mathbf r_{\mathrm{Tx}},\mathbf r_n)
=
\mathbf f_{T,n}(\mathbf r_n)
\mathbf g_{\mathrm{Tx},T}^{H}(\mathbf r_{\mathrm{Tx}})
\in
\mathbb{C}^{M_r\times M_t},
\end{equation}
where $\mathbf g_{\mathrm{Tx},T}(\mathbf r_{\mathrm{Tx}})
\in\mathbb C^{M_t\times 1}$
and $\mathbf f_{T,n}(\mathbf r_n) \in\mathbb C^{M_r\times 1}$ denote the transmit- and receive-side field responses, respectively.

\noindent Using the field-response model, the Tx-BS to target channel is expressed as:
\begin{equation}
\mathbf g_{\mathrm{Tx},T}(\mathbf r_{\mathrm{Tx}})
=
\beta_{\mathrm{Tx},T}
\tilde{\mathbf g}_{\mathrm{Tx},T}(\mathbf r_{\mathrm{Tx}}).
\end{equation}
\noindent Following the same path-loss model adopted for the jamming links, $\beta_{\mathrm{Tx},T}$ is modeled as:
\begin{equation}
\label{eq:beta-tx-target}
\beta_{\mathrm{Tx},T} = \sqrt{\mu_0\, d_{\mathrm{Tx},T}^{-\alpha}}\;z_{\mathrm{Tx},T},
\qquad
z_{\mathrm{Tx},T}\sim\mathcal{CN}(0,1),
\end{equation}
where $d_{\mathrm{Tx},T}$ is the distance between the Tx-BS and target, and $z_{\mathrm{Tx},T}$ captures the small-scale fading component. 

\noindent For the transmit-side target response, the phase displacement
induced at the $a$-th transmit MA is denoted by:
\begin{equation}
\rho_{T,a}^{t}
=
x_{\mathrm{Tx},a}
\cos\theta_T^{t}\sin\phi_T^{t}
+
y_{\mathrm{Tx},a}\sin\theta_T^{t},
\end{equation}
where $a \in \{1,\ldots,M_t\}$ indexes the transmit MA, whose coordinates $(x_{\mathrm{Tx},a},y_{\mathrm{Tx},a})$ specify its position with respect to the origin of the transmit mobility region $\mathcal{R}_{\mathrm{Tx}}$, and $\theta_T^{t}$ and $\phi_T^{t}$ denote the azimuth and elevation angles of departure from the Tx-BS
toward the target. Stacking all the phase responses yields the transmit FRV given by:
\begin{equation}
\widetilde{\mathbf g}_{\mathrm{Tx},T}
(\mathbf r_{\mathrm{Tx}})
=
\begin{bmatrix}
e^{j\frac{2\pi}{\lambda}\rho_{T,1}^{t}}\\
\vdots\\
e^{j\frac{2\pi}{\lambda}\rho_{T,M_t}^{t}}
\end{bmatrix}
\in\mathbb C^{M_t\times 1}.
\end{equation}

\noindent Similarly, the target to Rx-BS-$n$ channel is given by
\begin{equation}
\label{eq:frv_n}
\mathbf f_{T,n}(\mathbf r_n)
=
\beta_{T,n}
\tilde{\mathbf f}_{T,n}(\mathbf r_n),
\end{equation}
with 
\begin{equation}
\label{eq:pl_n}
\beta_{T,n}
=
\sqrt{\mu_0d_{T,n}^{-\alpha}}
\,z_{T,n},
\qquad
z_{T,n}\sim\mathcal{CN}(0,1),
\end{equation}
where $d_{T,n}$ denotes the distance between the target and Rx-BS-$n$.

\noindent For the receive-side target response, the phase displacement
at the $m$-th receive MA of Rx-BS-$n$ is denoted by:
\begin{equation}
\label{eq:phase_disp_n}
\rho_{T,n,m}^{r}
=
x_{n,m}
\cos\theta_{T,n}^{r}\sin\phi_{T,n}^{r}
+
y_{n,m}\sin\theta_{T,n}^{r},
\end{equation}
where $m \in \{1,\ldots,M_r\}$ indexes the receive MA at Rx-BS-$n$, whose coordinates $(x_{n,m},y_{n,m})$ specify its position with respect to the origin of the receive mobility region $\mathcal{R}_n$, and $\theta_{T,n}^{r}$ and $\phi_{T,n}^{r}$ denote the azimuth and elevation angles of arrival of the target echo at Rx-BS-$n$, respectively. Stacking all the phase responses gives:
\begin{equation}
\label{eq:frv_tild_n}
\tilde{\mathbf f}_{T,n}(\mathbf r_n)
=
\begin{bmatrix}
e^{j\frac{2\pi}{\lambda}\rho^{r}_{T,n,1}} \\
\vdots \\
e^{j\frac{2\pi}{\lambda}\rho^{r}_{T,n,M_r}}
\end{bmatrix}.
\end{equation}

%%%%%%%%%%%%%%

In practical sensing environments, residual clutter reflections from unintended scatterers are also present. In our system model, $S$ clutter scatterers are selected and each clutter path is modeled using the same field-response framework as the target link \cite{clutter1,clutter2}:
\begin{equation}
\mathbf H_{n,C_s}
=
\mathbf f_{n,C_s}(\mathbf r_n)
\mathbf g_{\mathrm{Tx},C_s}^{H}(\mathbf r_{\mathrm{Tx}}) \in\mathbb C^{M_r\times M_t},
\end{equation}
where $C_s$ denotes the $s$-th clutter scatterer,
$s\in\{1,\ldots,S\}$. The corresponding transmit- and
receive-side field responses are constructed following the
same formulation as the target channel by replacing $T$ with
$C_s$ in equations~\eqref{eq:frv_n}--\eqref{eq:frv_tild_n}.

Moreover, each Rx-BS-$n$ is subject to interference from $J$ malicious jammers. The corresponding jammer-to-Rx-BS-$n$ channel is modeled using the field-response framework: 
\begin{equation}
\mathbf{h}_{J_j,n}(\mathbf{r}_n)
=
\mathbf{F}_{J_j,n}^{H}(\mathbf{r}_n)
\mathbf{\Lambda}_{J_j,n}
\mathbf{g}_{J_j,n}
\in \mathbb{C}^{M_r\times 1},
\label{eq:jammer_rx_channel}
\end{equation}
where
$\mathbf{F}_{J_j,n}(\mathbf{r}_n)
\in\mathbb{C}^{L_{J_j,n}^{r}\times M_r}$
is the FRM at Rx-BS $n$,
$\mathbf{g}_{J_j,n}
\in\mathbb{C}^{L_{J_j,n}^{t}\times 1}$
is the FRV associated with jammer $j$, and
$\mathbf{\Lambda}_{J_j,n}
\in\mathbb{C}^{L_{J_j,n}^{r}\times L_{J_j,n}^{t}}$
is the corresponding PRM. Here,
$L_{J_j,n}^{t}$ and $L_{J_j,n}^{r}$ denote the numbers of
jammer-side and Rx-BS-side propagation paths, respectively.
\noindent The associated field-response construction follows the same formulation introduced in the communication model.

Due to the non-cooperative nature of the jammers, perfect CSI of the jammer-to-Rx-BS links is unavailable. Following the
imperfect-CSI model introduced for the jammer-to-user links in~\eqref{eq:g_hat}, the true channel is expressed as
\begin{equation}
\mathbf{h}_{J_j,n}(\mathbf{r}_n)
=
\widehat{\mathbf{h}}_{J_j,n}(\mathbf{r}_n)
+
\mathbf{e}_{J_j,n}(\mathbf{r}_n),
\label{eq:jammer_rx_icsi}
\end{equation}
where
$\widehat{\mathbf{h}}_{J_j,n}(\mathbf{r}_n)
\in\mathbb{C}^{M_r\times 1}$
and
$\mathbf{e}_{J_j,n}(\mathbf{r}_n)
\in\mathbb{C}^{M_r\times 1}$
denote the estimated channel and the channel-estimation error,
respectively. Under MMSE estimation, these two vectors are
uncorrelated and distributed as
\begin{align}
\widehat{\mathbf{h}}_{J_j,n}
&\sim
\mathcal{CN}
\left(
\mathbf{0},
(1-\epsilon_{J_j,n})
\mu_{J_j,n}\mathbf{I}_{M_r}
\right),\\
\mathbf{e}_{J_j,n}
&\sim
\mathcal{CN}
\left(
\mathbf{0},
\epsilon_{J_j,n}
\mu_{J_j,n}\mathbf{I}_{M_r}
\right),
\label{eq:jammer_rx_icsi_distribution}
\end{align}
where $\mathbf{I}_{M_r}\in\mathbb{R}^{M_r\times M_r}$ denotes the
$M_r$-dimensional identity matrix, $\mu_{J_j,n}$ denotes the
average large-scale channel power between jammer $j$ and
Rx-BS $n$, and $\epsilon_{J_j,n}\in[0,1]$ denotes the
normalized channel-estimation error variance. 

After applying the receive combiner $\mathbf u_n$, the received signal at Rx-BS-$n$ is
\begin{equation}
\begin{aligned}
y_n
&=
\gamma_T
\mathbf u_n^{H}
\mathbf H_n
\mathbf x_{\mathrm{Tx}}
+
\sum_{s=1}^{S}
\gamma_{C_s}
\mathbf u_n^{H}
\mathbf H_{n,C_s}
\mathbf x_{\mathrm{Tx}}
\\
&\quad+
\sum_{j=1}^{J}
\sqrt{P_J}
\mathbf u_n^{H}
\mathbf h_{J_j,n}
s_{J,j}
+
\mathbf u_n^{H}\mathbf n_n,
\end{aligned}
\end{equation}

\noindent where $\gamma_T$ is the target reflection coefficient representing the average reflected signal strength from the target, and $\gamma_{C_s}$ is the reflection coefficient of clutter component $s$, representing the average reflected signal strength from the corresponding scatterer. We assume $\gamma_T$ and $\gamma_{C_s}$ to be deterministic positive scalars, as commonly done in ISAC and radar literature~\cite{rcs_scalar1,rcs_scalar3}. Here, $\mathbf n_n\sim\mathcal{CN}(\mathbf 0,\sigma_n^2\mathbf I)$ denotes the thermal noise vector at Rx-BS-$n$ and since the transmitted signal is known at the receivers, the direct Tx-BS to Rx-BS interference is assumed to be removed using standard cancellation techniques such as successive interference cancellation \cite{cancellation1,cancellation4}.

To evaluate sensing performance, we define a system-wide echo SINR that characterizes the effective strength of the reflected signal after fusion. The echo SINR serves as a tractable metric that captures the combined effects of beamforming gain, spatial diversity, and jamming interference, and is widely adopted in recent ISAC literature \cite{CellFree_ISAC_MIMO_Systems,SINR2,SINR3}. The SINR equation is defined in \eqref{eq:echo_sinr_full} where the denominator captures residual clutter interference, jamming under imperfect CSI, and thermal noise. The overall echo SINR aggregates the individual contributions from all $N$ receiving BSs, reflecting the system-wide sensing performance achieved through centralized fusion.

\begin{figure*}[t]
\begin{equation}
\begin{aligned}
\mathrm{SINR}_{\rm echo}
=
\sum_{n=1}^{N}
\frac{
\gamma_T^2
\sum_{k=1}^{K}
\left|
\mathbf u_n^{H}
\mathbf f_{T,n}
\mathbf g_{\mathrm{Tx},T}^{H}
\mathbf w_k
\right|^2
}{
\sum_{s=1}^{S}
\gamma_{C_s}^2
\sum_{k=1}^{K}
\left|
\mathbf u_n^{H}
\mathbf f_{n,C_s}
\mathbf g_{\mathrm{Tx},C_s}^{H}
\mathbf w_k
\right|^2
+
\sum_{j=1}^{J}
P_J
\left(
\left|
\mathbf u_n^{H}\hat{\mathbf h}_{J_j,n}
\right|^2
+
\mathbb{E}
\left[
\left|
\mathbf u_n^{H}\mathbf e_{J_j,n}
\right|^2
\right]
\right)
+
\sigma_n^2\|\mathbf u_n\|^2
}.
\end{aligned}
\label{eq:echo_sinr_full}
\end{equation}
\end{figure*}

\section{Problem Formulation}
The objective is to jointly optimize the transmit precoders, receive beamformers, and MA positions at both the transmitter and receiving BSs in order to maximize sensing performance in the presence of malicious jamming and environmental clutter, while simultaneously guaranteeing reliable downlink communication. Specifically, the goal is to maximize the system-wide echo SINR by jointly exploiting the spatial degrees of freedom provided by beamforming and antenna mobility.

The optimization variables include the downlink precoders
$\mathbf{W} = [\mathbf{w}_1,\ldots,\mathbf{w}_K] \in \mathbb{C}^{M_t \times K}$, the receive beamformers $\mathcal{U}=\{\mathbf{u}_n\}_{n=1}^{N}$ with $\mathbf{u}_n\in\mathbb{C}^{M_r}$, the transmit MA position vector $\mathbf r_{\mathrm{Tx}} \in \mathcal{R}_{\mathrm{Tx}}^{M_t}$, and the receive MA position vectors $\{\mathbf r_n\}_{n=1}^{N}$ with $\mathbf r_n \in \mathcal{R}_n^{M_r}$.

The resulting optimization problem is formulated as
\begin{align}
\max_{\mathbf{W},\,\mathcal{U},\,\mathbf r_{\mathrm{Tx}},\,\{\mathbf r_n\}_{n=1}^{N}} \quad
&\mathrm{SINR}_{\rm echo}(\mathbf{W},\mathcal{U},\mathbf r_{\mathrm{Tx}},\{\mathbf r_n\})
\label{eq:opt-sense-max}\\
\text{s.t.}\quad 
& \operatorname{tr}(\mathbf{W}\mathbf{W}^H)\le P_{\max}, \tag{C1} \\
& R_k(\mathbf{W},\mathbf r_{\mathrm{Tx}}) \ge R_k^{\min}, 
\quad \forall~ k=1,\ldots,K, \tag{C2} \\
& \|\mathbf{u}_n\| = 1,
\quad n=1,\dots,N, \tag{C3} \\
& \mathbf r_{\mathrm{Tx}} \in \mathcal{R}_{\mathrm{Tx}}^{M_t}, \tag{C4} \\
& \mathbf r_n \in \mathcal{R}_n^{M_r},
\quad n=1,\dots,N, \tag{C5} \\
& \|\mathbf r_{\mathrm{Tx},a} - \mathbf r_{\mathrm{Tx},a'}\|_2^2 
\ge (d_{\min}^{\mathrm{Tx}})^2,
\notag\\
& \hspace{1.2cm} \forall a \neq a', \tag{C6} \\
& \|\mathbf r_{n,m} - \mathbf r_{n,m'}\|_2^2 
\ge (d_{\min}^{\mathrm{Rx}})^2,
\notag\\
& \hspace{1.2cm} \forall m \neq m',\; \forall n. \tag{C7}
\end{align}

Constraint (C1) enforces the total transmit power budget at the Tx-BS, while (C2) guarantees a minimum communication QoS requirement for each downlink user. Constraint (C3) normalizes the receive beamformers to avoid arbitrary scaling. Constraints (C4) and (C5) ensure that all transmit and receive MAs remain within their respective feasible mobility regions. Finally, constraints (C6) and (C7) impose minimum antenna spacing requirements at the transmitter and receivers, respectively, to prevent the physical overlapping of the antennas.

The objective function $\mathrm{SINR}_{\rm echo}$ quantifies the overall sensing performance achieved through the fusion of observations from all Rx-BSs while accounting for target reflections, clutter, jammer interference, and imperfect CSI. Accordingly, the sensing performance throughout this paper is evaluated using the fused echo SINR (reported in dB), which serves as the optimization objective of the proposed framework.

The formulated problem is highly non-convex due to several factors. First, both the sensing and communication SINRs are fractional nonlinear functions of the optimization variables. Second, the beamforming variables are strongly coupled with the MA positions through the position-dependent field-response channel models. Third, clutter and imperfect CSI introduce additional non-convex interference terms. Finally, the antenna spacing constraints create non-convex feasible regions for the MA positions. Therefore, obtaining a globally optimal solution through conventional optimization methods is computationally intractable which motivates the development of learning-based optimization approaches.

\section{Solution Approach}
As mentioned previously, the joint design of transmit precoders, receive combiners, and MA positions in ISAC systems leads to a highly coupled and non-convex optimization problem. Traditional solvers, like alternating optimization (AO) or successive convex approximation (SCA), typically require repeated matrix inversions and  iterative updates, resulting in high computational complexity, which limits their ability to adapt in dynamic environments. On the other hand, pure deep-learning-based approaches often operate as black-boxes that directly map channel state information into optimization variables, demanding large training datasets and often struggling to generalize across new environments.

To address these limitations, we propose a GML framework that learns transferable update rules instead of directly predicting optimization variables. The proposed framework follows a meta-learning paradigm in which the optimizer is trained across multiple channel realizations and environments to learn update strategies that generalize efficiently to unseen scenarios. Specifically, let $\mathbf W$, $\{\mathbf u_n\}_{n=1}^N$, and $\mathbf r$ denote the transmit precoders, receive combiners, and MA position vectors, respectively, and let $\mathcal L$ denote the meta-loss function defined in Section~IV-B. Accordingly, the optimizer takes as input the gradients of the loss function ($\nabla_{\mathbf W}\mathcal L$, $\nabla_{\mathbf u_n}\mathcal L$, $\nabla_{\mathbf r}\mathcal L$) and outputs refined updates for the optimization variables ($\Delta\mathbf W$, $\Delta\mathbf u_n$, $\Delta\mathbf r$). This preserves gradient-driven optimization while improving adaptability compared to conventional fixed-step gradient methods and purely black-box learning approaches. Moreover, because the optimizer is trained across many environments, it can rapidly adapt to new channel realizations using only a few inner-loop updates.

\subsection{Architecture of Learned Update Rules}

The central idea of the proposed framework is that the update directions for the precoders $\mathbf W$, receive combiners $\mathcal U$, and MA positions $\mathbf r$ are not manually designed using fixed gradient steps with fixed-step sizes, but rather learned through parametric optimizers that adapt across different tasks. This allows the optimizer to learn more effective update trajectories under adversarial jamming and multiple system constraints.

To this end, neural optimizers are constructed for the transmit precoders and receive combiners as
\begin{align}
\Delta\mathbf W &= \mathrm{PN}_W\!\left(\nabla_{\mathbf W}\mathcal L;\,\phi_W\right),
\qquad \mathbf W \leftarrow \mathbf W + \Delta\mathbf W, \label{eq:pnw}\\
\Delta\mathbf u_n &= \mathrm{PN}_U\!\left(\nabla_{\mathbf u_n}\mathcal L;\,\phi_U\right),
\qquad \mathbf u_n \leftarrow \mathbf u_n + \Delta\mathbf u_n, \quad \forall n. \label{eq:pnu}
\end{align}

A third neural optimizer is then introduced for the MA position variables:
\begin{align}
\Delta\mathbf r
&= \Delta_{\max}\tanh\!\left(\mathrm{PN}_R\!\left(\nabla_{\mathbf r}\mathcal L;\,\phi_R\right)\right),
\qquad \mathbf r \leftarrow \mathbf r + \Delta\mathbf r.
\label{eq:pnr}
\end{align}

$\mathrm{PN}_W$, $\mathrm{PN}_U$, and $\mathrm{PN}_R$ denote lightweight multilayer perceptrons (MLPs) parameterized by $\phi_W$, $\phi_U$, and $\phi_R$, respectively. Each network takes the corresponding loss gradients as input and outputs the update directions $\Delta\mathbf W$, $\Delta\mathbf u_n$, and $\Delta\mathbf r$, which are then added to the current iterates.

Unlike conventional gradient descent with fixed learning rates, the proposed update networks implicitly learn adaptive step sizes and update directions based on the local gradient geometry. Furthermore, because $\mathrm{PN}_W$, $\mathrm{PN}_U$, and $\mathrm{PN}_R$ are trained across multiple channel realizations and environments, they learn generic update rules that transfer effectively to unseen scenarios and adapt quickly with fewer steps during deployment.

The MA position updates differ from the beamforming updates because the antenna coordinates are constrained within a bounded mobility region. To ensure stable optimization and prevent excessively large spatial updates, the position optimizer output is passed through a $\tanh(\cdot)$ activation and scaled by $\Delta_{\max}$. This constrains each antenna displacement within a physically feasible range while preserving differentiability during training. The MA positions are then projected onto the feasible mobility region after each update.

\subsection{Meta-Loss Function and Constraints Handling}
Let $\mathbf r=\{\mathbf r_{\mathrm{Tx}},\mathbf r_1,\ldots,\mathbf r_N\}$ denote the collection of all Tx-BS and Rx-BS MA position vectors. Since the MA positions directly determine the field-response vectors and hence the position-dependent channels, the communication and sensing metrics must be expressed as functions of both the optimization variables and the MA geometry. Accordingly, let
$\mathrm{SINR}_k(\mathbf W,\mathbf r_{\mathrm{Tx}})$ denote the communication SINR of user $k$, and
$\mathrm{SINR}_{\rm echo}(\mathbf W,\mathcal U,\mathbf r)$ denote the fused echo SINR at the fusion center. Following the meta-learning framework, we construct a meta-loss function as the sum of a negative performance term and a few constraint penalties:
\begin{align}
\mathcal L(\mathbf W,\mathcal U,\mathbf r)
&= L^{\text{echo}} + L^{\text{QoS}} + L^{\text{sense}} + L^{\text{norm}}_u + L^{\text{spacing}}.
\end{align}

The first term corresponds to the negative fused echo SINR:
\begin{equation}
L^{\text{echo}} = -\,\mathrm{SINR}_{\rm echo}(\mathbf W,\mathcal U,\mathbf r).
\end{equation}

The QoS and sensing constraints are enforced through penalty functions:
\begin{align}
L^{\text{QoS}} &=
\sum_{k=1}^K
\zeta_1 \,\chi_1\!\left(
R_k^{\min}
-
\log_2\!\big(1+\mathrm{SINR}_k(\mathbf W,\mathbf r_{\mathrm{Tx}})\big)
\right), \\
L^{\text{sense}} &=
\zeta_2 \,\chi_1\!\left(
\eta
-
\mathrm{SINR}_{\rm echo}(\mathbf W,\mathcal U,\mathbf r)
\right).
\end{align}

The QoS term penalizes users whose achievable rates fall below the minimum requirement $R_k^{\min}$, while the sensing term penalizes fused echo SINR below the target threshold $\eta$. Since the communication channels depend on the Tx-BS MA geometry and the sensing channels depend on both transmit and receive MA geometries, the corresponding penalties are functions of the associated position vectors.

The unit-norm constraint on the receive combiners is enforced as
\begin{equation}
L^{\text{norm}}_u = \zeta_3 \sum_{n=1}^{N} \chi_1\!\left(\|\mathbf{u}_n\|_2 - 1\right).
\end{equation}
This term ensures that the receive beamformers remain within a physically stable region.

The minimum-spacing constraints between MA elements are enforced by the loss function defined in \eqref{eq:spacingloss}.

\begin{figure*}[!t]
\begin{equation}
\label{eq:spacingloss}
\resizebox{\textwidth}{!}{$\displaystyle
L^{\text{spacing}}
= \zeta_4 \Bigg[
\sum_{a\neq a'}
\chi_1\!\left(d_{\min}^{\mathrm{Tx}}-\|\mathbf r_{\mathrm{Tx},a}-\mathbf r_{\mathrm{Tx},a'}\|_2\right)
\left((d_{\min}^{\mathrm{Tx}})^2-\|\mathbf r_{\mathrm{Tx},a}-\mathbf r_{\mathrm{Tx},a'}\|_2^2\right)
+
\sum_{n=1}^{N}\sum_{m\neq m'}
\chi_1\!\left(d_{\min}^{\mathrm{Rx}}-\|\mathbf r_{n,m}-\mathbf r_{n,m'}\|_2\right)
\left((d_{\min}^{\mathrm{Rx}})^2-\|\mathbf r_{n,m}-\mathbf r_{n,m'}\|_2^2\right)
\Bigg].
$}
\end{equation}
\end{figure*}

Here, $a,a'\in\{1,\ldots,M_t\}$ index the transmit MAs at the Tx-BS, and $m,m'\in\{1,\ldots,M_r\}$ index the receive MAs at Rx-BS $n$, consistent with the antenna coordinates $\mathbf{r}_{\mathrm{Tx},a}$ and $\mathbf{r}_{n,m}$ introduced in Section~II. The thresholds $d_{\min}^{\mathrm{Tx}}$ and $d_{\min}^{\mathrm{Rx}}$ denote the minimum required inter-antenna spacing at the Tx-BS and each Rx-BS, respectively, as defined by constraints (C6)--(C7). This term enforces the minimum-spacing requirements between antenna elements by penalizing configurations that violate the prescribed separation distances. The gating function $\chi_1(\cdot)$ is defined as
\begin{equation}
\chi_1(x) =
\begin{cases}
1, & x > 0, \\
0, & x \leq 0 .
\end{cases}
\end{equation}
When $x \leq 0$, the constraint is satisfied and the gating function is zero, effectively deactivating the penalty term. Conversely, when $x > 0$, the constraint is violated and the gating function returns one, thereby activating the corresponding penalty term.

The parameters $\zeta_1, \zeta_2, \zeta_3,$ and $\zeta_4$ are regularization coefficients that control the strength of the QoS, sensing, unit-norm, and spacing penalties, respectively, and therefore directly influence convergence behavior and training stability.

Regarding the power constraint, the total transmit power budget
$\sum_{k=1}^K \|\mathbf w_k\|^2 \leq P_{\max}$ is enforced through projection rather than an explicit penalty term. After every update step, the precoder matrix $\mathbf W$ is projected onto the feasible power set:
\begin{align}
\mathbf W &\leftarrow
\begin{cases}
{\mathbf W}, & \|{\mathbf W}\|_F^2 \le P_{\max}, \\[2mm]
\displaystyle \sqrt{\frac{P_{\max}}{\|{\mathbf W}\|_F^2}}\,{\mathbf W}, & \text{otherwise}.
\end{cases}
\end{align}

Similarly, the box constraints on the MA positions are enforced through explicit projection after each position update. Let $\mathbf r$ denote the vector collecting all transmit and receive MA coordinates, and let $[r_i^{\min}, r_i^{\max}]$ denote the interval for each coordinate based on the feasible regions $\mathcal R_{\mathrm{Tx}}^{M_t}$ and $\mathcal R_n^{M_r}$. The projection is given by
\begin{equation}
r_i \;\leftarrow\;
\begin{cases}
r_i,        & r_i^{\min} \le r_i \le r_i^{\max}, \\
r_i^{\min}, & r_i < r_i^{\min}, \\
r_i^{\max}, & r_i > r_i^{\max},
\end{cases}
\qquad \forall i.
\label{eq:pos-proj}
\end{equation}

This guarantees that all MA coordinates remain within their feasible mobility regions throughout the optimization process.

\subsection{Meta-Learning Cycle}
The training process, summarized in Algorithm~\ref{alg:meta_optimizer}, consists of three nested loops: the inner loop (fast adaptation, indexed by $i=1,\ldots,N_i$), the episode loop (new environment per episode, $j=1,\ldots,N_o$), and the epoch loop (meta-update, $e=1,\ldots,N_e$). At each episode, the optimization variables $\mathbf W^{(0)}$, $\{\mathbf u_n^{(0)}\}$, and $\mathbf r^{(0)}$ are reinitialized and adapted through the learned updates in \eqref{eq:pnw}--\eqref{eq:pnr}, using gradients of the meta-loss $\mathcal L$ defined in Section~IV-B.

MA positions are updated only once every $T_r$ iterations rather than at every step because rebuilding the position-dependent field-response channels results in a dominant computational cost, so this reduces the training burden while still allowing the antenna positions to effectively explore the feasible mobility region. Between position updates, the previous MA positions and channel realizations are retained while only the beamforming variables are refined.

Following inner-loop adaptation, the episode loss is accumulated to form the average meta-loss
\begin{equation}
\bar{\mathcal L}=\frac{1}{N_o}\sum_{j=1}^{N_o}\mathcal L_j,
\end{equation}
which is used to update the meta-parameters $(\phi_W,\phi_U,\phi_R)$ via Adam. These meta-parameters are retained across episodes, whereas the optimization variables $(\mathbf W,\mathcal U,\mathbf r)$ are reinitialized at the start of each new episode. During deployment, the learned meta-parameters are frozen and only the inner-loop adaptation is executed on unseen channel realizations, enabling rapid adaptation without additional meta-training. 
 
\begin{algorithm}[h]
\caption{Proposed Gradient-Based Meta-Optimizer}
\label{alg:meta_optimizer}
\footnotesize
\begin{algorithmic}[1]
\Require Channels ; budgets $P_{\max},P_J$; noises $\{\sigma_n^2\},\{\sigma_k^2\}$; QoS $\{R_k^{\min}\}$; sensing floor $\eta$;
weights $\zeta_1,\zeta_2,\zeta_3,\zeta_4$; learning rates $\alpha_U$,$\alpha_W$,$\alpha_R$ ; MA regions $\mathcal R_{\mathrm{Tx}}^{M_t},\{\mathcal R_n^{M_r}\}$; displacement cap $\Delta_{\max}$; spacing thresholds $d_{\min}^{\mathrm{Tx}},d_{\min}^{\mathrm{Rx}}$; position-update period $T_r$; loop sizes $(N_i,N_o,N_e)$. 

\State Initialize meta-parameters $(\phi_W,\phi_U,\phi_R)$ of PN$_W$, PN$_U$, PN$_R$.

\For{$e=1$ \textbf{to} $N_e$} \Comment{Epoch}
  \State $\mathcal L_{\mathrm{epoch}} \leftarrow 0$
  \For{$j=1$ \textbf{to} $N_o$} \Comment{Episode}
    \State Initialize $\mathbf W^{(0)}$, $\{\mathbf u_n^{(0)}\}$, $\mathbf r^{(0)}$
    \For{$i=1$ \textbf{to} $N_i$} \Comment{Inner adaptation}
      \State Compute sensing and communication metrics
      \State Compute $\mathrm{SINR}_{\rm echo}(\mathbf W^{(i-1)},\{\mathbf u_n^{(i-1)}\},\mathbf r^{(i-1)})$
      \State Compute $\{\mathrm{SINR}_k(\mathbf W^{(i-1)},\mathbf r_{\mathrm{Tx}}^{(i-1)})\}_{k=1}^K$
      \State Construct meta-loss
      \State $L^{\mathrm{echo}} \leftarrow -\,\mathrm{SINR}_{\mathrm{echo}}$

       \State $L^{\mathrm{QoS}} \leftarrow \zeta_1
      \displaystyle \sum_{k=1}^K
      \chi_1\!\big(R_k^{\min} - \log_2(1+\mathrm{SINR}_k)\big)$

      \State $L^{\mathrm{sense}} \leftarrow \zeta_2 \,
      \chi_1\!\big(\eta - \mathrm{SINR}_{\mathrm{echo}}\big)$

      \State $L^{\mathrm{norm}}_u \leftarrow \zeta_3
      \displaystyle \sum_{n=1}^N \chi_1\!\big(\|\mathbf u_n^{(i-1)}\|_2 - 1\big)$

      \State Compute $L^{\mathrm{spacing}}$ from the MA spacing-penalty term in \eqref{eq:spacingloss}

      \State $\mathcal L \leftarrow L^{\mathrm{echo}} + L^{\mathrm{QoS}} +
      L^{\mathrm{sense}} + L^{\mathrm{norm}}_u + L^{\mathrm{spacing}}$

      \State Backpropagate through $\mathcal L$ to obtain gradients
      \State Compute $\nabla_{\mathbf W}\mathcal L$ and $\nabla_{\mathbf u_n}\mathcal L$, $\forall n$

      \State Update beamforming variables
      \State $\Delta\mathbf W \leftarrow \text{PN}_W(\nabla_{\mathbf W}\mathcal L;\phi_W)$;\quad 
       $\mathbf W^{(i)} \leftarrow \mathbf W^{(i-1)} + \Delta\mathbf W$

      \For{$n=1$ \textbf{to} $N$}
        \State $\Delta\mathbf u_n \leftarrow \text{PN}_U(\nabla_{\mathbf u_n}\mathcal L;\phi_U)$ ;\quad 
        $\mathbf u_n^{(i)} \leftarrow \mathbf u_n^{(i-1)} + \Delta\mathbf u_n$
      \EndFor

      \State Project transmit precoders onto the power-feasible set

      \If{$\|\mathbf W^{(i)}\|_F^2 > P_{\max}$}
        \State $\mathbf W^{(i)} \leftarrow
        \sqrt{P_{\max}/\|\mathbf W^{(i)}\|_F^2}\;\mathbf W^{(i)}$
      \EndIf

      \State Periodic MA position adaptation

      \If{$i \bmod T_r = 0$}

        \State Compute $\nabla_{\mathbf r}\mathcal L$

        \State $\Delta\mathbf r \leftarrow
        \Delta_{\max}\tanh\!\left(
        \text{PN}_R(\nabla_{\mathbf r}\mathcal L;\phi_R)
        \right)$

        \State $\mathbf r^{(i)} \leftarrow
        \mathbf r^{(i-1)} + \Delta\mathbf r$

        \State Apply per-coordinate clip from eq.~\eqref{eq:pos-proj} to $\mathbf r^{(i)}$

        \State Rebuild position-dependent channels from $\mathbf r^{(i)}$

      \Else

        \State $\mathbf r^{(i)} \leftarrow \mathbf r^{(i-1)}$

      \EndIf

    \EndFor

    \State $\mathcal L_{\mathrm{epoch}} \leftarrow \mathcal L_{\mathrm{epoch}} + \mathcal L$

  \EndFor

  \State $\bar{\mathcal L} \leftarrow \mathcal L_{\mathrm{epoch}}/N_o$

  \State Update meta-parameters using Adam

  \State $\phi_W \leftarrow \phi_W + \alpha_W \cdot
  \text{Adam}(\nabla_{\phi_W}\bar{\mathcal L},\phi_W)$

  \State $\phi_U \leftarrow \phi_U + \alpha_U \cdot
  \text{Adam}(\nabla_{\phi_U}\bar{\mathcal L},\phi_U)$

  \State $\phi_R \leftarrow \phi_R + \alpha_R \cdot
  \text{Adam}(\nabla_{\phi_R}\bar{\mathcal L},\phi_R)$

\EndFor

\State \textbf{return} trained meta-optimizers $(\phi_W,\phi_U,\phi_R)$

\end{algorithmic}
\end{algorithm}

\begin{figure*}[!t]
  \centering
  \includegraphics[width=0.6\textwidth]{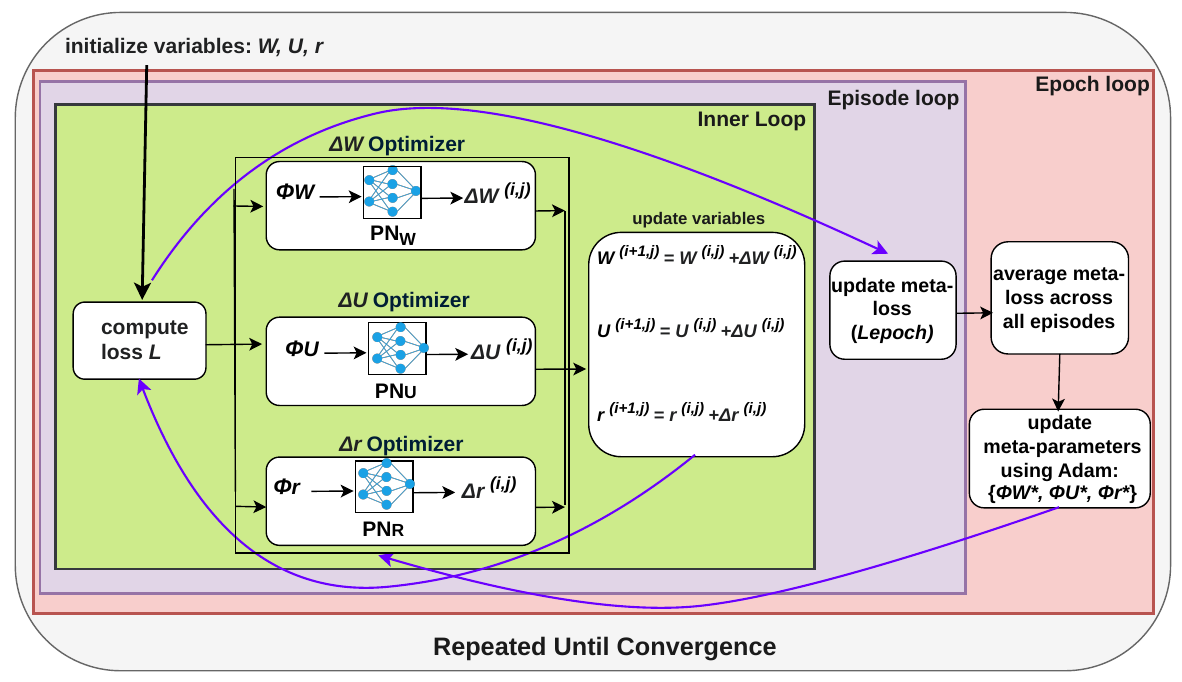}
  \captionsetup{font=normalsize}
  \caption{Meta-learning architecture.}
  \label{fig:meta_learning_process}
\end{figure*}

To provide a clearer understanding of the proposed meta-learning process, Fig.~\ref{fig:meta_learning_process} illustrates the overall architecture.

\section{Numerical Evaluation}

\subsection{Simulation Setup}
We consider the multistatic ISAC system described in Section~\ref{sec:sys_model}, where $J=4$ single-antenna jammers transmit interference signals with power $P_J$ to degrade the sensing performance. The environment also contains $S=3$ randomly distributed clutter scatterers that introduce clutter reflections. Initially, the Tx-BS and each Rx-BS are equipped with $M_t=4$ and $M_r=4$ FPAs, respectively, while the number of spatially distributed Rx-BSs is varied as $N\in\{1,2,3,4\}$. The Tx-BS operates under a total transmit power constraint $P_{\max}$ and simultaneously serves $K=3$ single-antenna communication users while probing a sensing target. Each communication user is required to satisfy a minimum QoS rate threshold of $R_k^{\min}$. Next, the FPAs are replaced by MAs at both the Tx-BS and all Rx-BSs. This introduces additional spatial degrees of freedom into the multistatic architecture, improving both communication and sensing performance. The key simulation parameters are summarized in Table~\ref{T1}.

\begin{table}[!t]
\caption{Simulation setup parameters}
\label{T1}
\centering
\footnotesize
\renewcommand{\arraystretch}{1.15}
\setlength{\tabcolsep}{4pt}
\begin{tabular}{lc|lc}
\hline
\textbf{Param.} & \textbf{Value} & \textbf{Param.} & \textbf{Value} \\
\hline
$P_t$ & $20~\mathrm{dBm}$ & $P_J$ & $15~\mathrm{dBm}$ \\
$\sigma_k^2,\sigma_n^2$ & $-96~\mathrm{dBm}$ & $R_k^{\min}$ & $1~\mathrm{bps/Hz}$ \\
$d_{\mathrm{Tx},T}$ & $\approx 200~\mathrm{m}$ & $d_{\mathrm{T},n}$ & $[86,135]~\mathrm{m}$ \\
$\alpha$ & $2.8$ & $\gamma_T,\gamma_{C_s}$ & $1$ \\
$\epsilon_{J_j,k},\epsilon_{J_j,n}$ & $0.3$ & $\zeta_1,\zeta_3$ & $1$ \\
$\zeta_2,\zeta_4$ & $2$ & $L_{c,k}^t$ , $L_{c,k}^r$ , $L_{J_j,n}^t$ , $L_{J_j,n}^r$ & $6$ \\
\hline
\end{tabular}
\end{table}

The proposed GML framework, employs three parametric neural optimizers, $\mathrm{PN}_W$, $\mathrm{PN}_U$, and $\mathrm{PN}_R$, which generate updates for the transmit
precoders, receive combiners, and MA positions, respectively. The networks are trained using Adam with learning rates $\alpha_W=\alpha_U=3.5\times10^{-3}$ and $\alpha_R=1\times10^{-3}$. Each network takes as input a real-valued representation of the gradient, yielding input dimensions of $4M_tK+1$ for $\mathrm{PN}_W$, $4M_rN+1$ for $\mathrm{PN}_U$, and $4(M_t+NM_r)+1$ for $\mathrm{PN}_R$. Each network is made of a single hidden layer of 256 neurons followed by a ReLU activation, and a linear output layer that generates the update vectors for the transmit precoders, receive beamformers, and MA positions, with output dimensions $2M_tK$, $2M_rN$, and $2(M_t+NM_r)$, respectively.

During meta-training, the meta-parameters $\phi_W,\phi_U,\phi_R$ are learned across multiple channel realizations. At deployment, $\phi_W,\phi_U,\phi_R$ are frozen with MA positions updated once every $T_r=5$ inner-loop iterations. Finally, all reported results are averaged over $150$ Monte Carlo realizations to ensure statistical reliability of the generated results.

\subsection{Simulation Results}
\subsubsection{Convergence Behavior of the Proposed Algorithm}
\begin{figure}[htbp]
  \centering
  \includegraphics[width=0.8\linewidth]{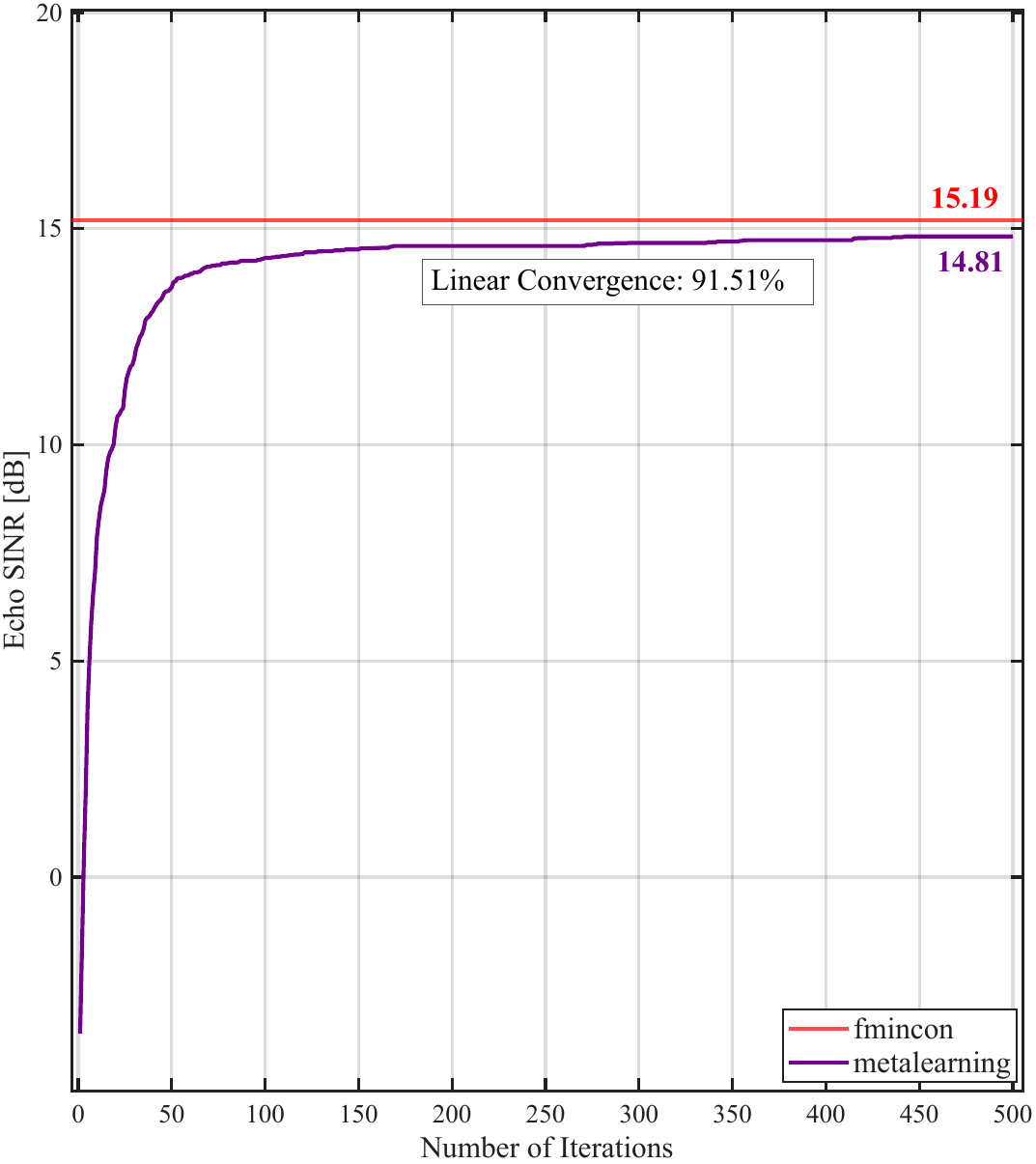}
  \caption{Convergence behavior at deployment of the proposed meta-learning optimizer compared with the fmincon benchmark.}
  \label{fig:ma_convergence}
\end{figure}

Fig.~\ref{fig:ma_convergence} illustrates the convergence of the proposed meta-learning-based optimizer for the MA-based multistatic ISAC system, benchmarked against the fmincon solver. The echo SINR increases steadily and monotonically, rising from an initial value of $-4.5$~dB to $13.93$~dB after $500$ iterations. Most of this performance gain is achieved early as the echo SINR reaches $14.19$~dB by iteration $50$ and $14.37$~dB by iteration $100$, after which the curve flattens out, settling at $14.81$~dB by iteration $250$ and remaining there through iteration $500$. This behavior confirms that the proposed optimizer converges in a numerically stable and progressively improving manner. Relative to the fmincon benchmark of $15.19$~dB, the meta-learning approach reaches roughly $91.51\%$ of this performance. This demonstrates that the proposed optimizer achieves comparable sensing performance while exhibiting stable convergence.

While Fig.~\ref{fig:ma_convergence} demonstrates the convergence behavior and sensing performance of the proposed solution, its practical advantage is also reflected in its computational efficiency. In the simulation setting considered, the proposed GML solution required approximately $10$s per channel realization, compared to $72$s for the fmincon benchmark, which corresponds to an approximately $7\times$ reduction in runtime. This demonstrates that the proposed framework can achieve sensing performance comparable to the benchmark while significantly reducing the computational burden associated with repeated optimization across channel realizations.

\subsubsection{Evaluating Echo SINR Versus Transmit Power for Different Numbers of Cooperating Receivers}
\begin{figure*}[!t]
  \centering
  \includegraphics[width=0.8\textwidth]{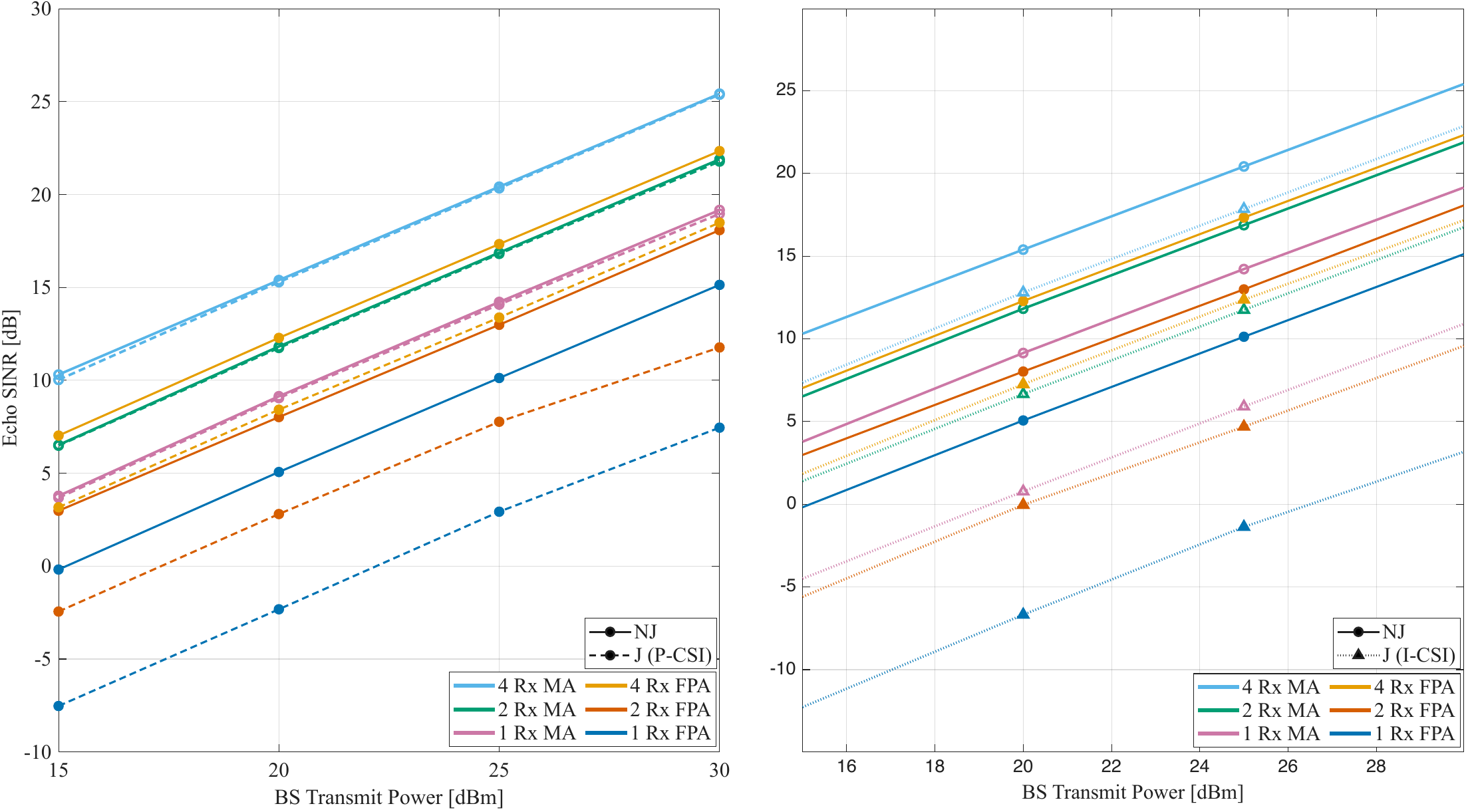}
  \caption{Echo SINR versus transmit power for FPA and MA configurations under jamming. Results are shown for (left) P-CSI and (right) I-CSI.}
  \label{fig:MAs}
\end{figure*}

The left plot in Fig.~\ref{fig:MAs} compares the echo SINR under no-jamming and jamming with perfect CSI (P-CSI) conditions for both the MA and FPA architectures, across $N\in\{1,2,4\}$ cooperating Rx-BSs. Equipping the system with MAs yields a substantial sensing gain. At $P_t=20$~dBm, the MA system outperforms the FPA baseline by around $3.5$~dB (almost $2.23\times$) for every value of $N$ tested, confirming that the additional spatial degrees of freedom offered by the MAs improve sensing performance. Moreover, under jamming, the MA system retains $97.6\%$ of its no-jamming SINR, demonstrating its ability to suppress jamming interference when it has knowledge of perfect CSI. The FPA architecture, in contrast, exposes a much larger vulnerability: at $N=1$, jamming degrades its echo SINR by $7.4$~dB, compared with a negligible $0.11$~dB drop for the MA system under the same conditions. At $N=4$, the FPA system still loses $3.8$~dB under jamming, while the MA system's loss remains minimal. These results confirm that the spatial degrees of freedom offered by MAs allow it to actively reposition the antenna elements to suppress jammer-induced interference, a capability not possible in the FPA baseline.

The right plot in Fig.~\ref{fig:MAs} presents the same comparison but under a more realistic scenario of imperfect jammer CSI. At $P_t=20$~dBm and $N=1$, jamming reduces the echo SINR of the MA system by $7.9$~dB, reflecting how CSI uncertainty limits the precision of jammer suppression even with MAs. However, increasing $N$ to $4$ reduces this loss to $2.78$~dB. This recovery proves that the spatial diversity can act as a mitigation mechanism complementary to the MAs' nulling capability. This is valuable when imperfect CSI constrains the effectiveness of MAs under adversarial conditions.

\subsubsection{Evaluating Echo SINR versus User Rate Threshold for Different Numbers of Cooperating Receivers}
\begin{figure}[htbp]
  \centering
  \includegraphics[width=0.8\linewidth]{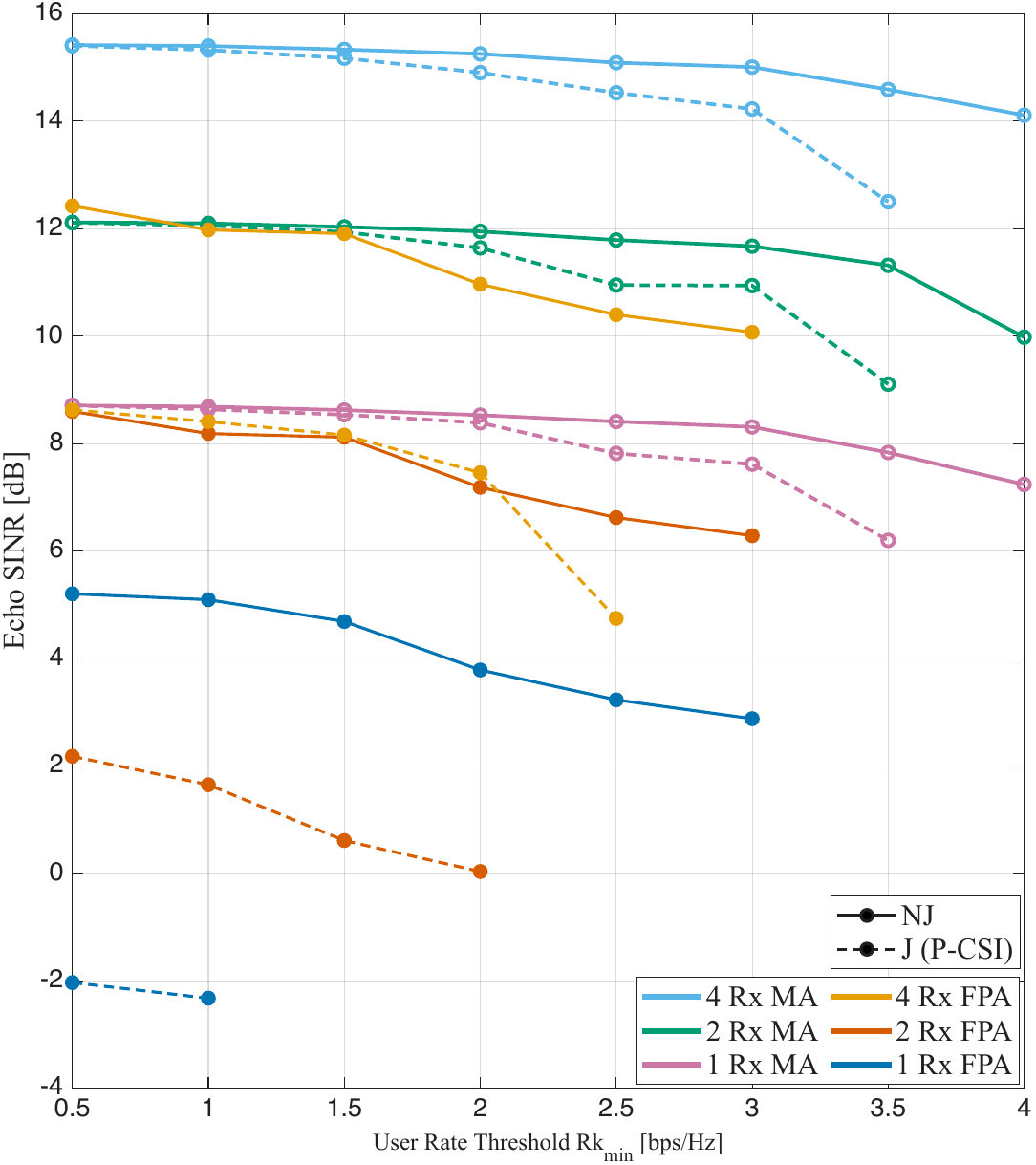}
  \caption{Echo SINR versus the user rate threshold under jamming and no-jamming conditions for different numbers of cooperating receivers.}
  \label{fig:rate_sweep}
\end{figure}

Fig.~\ref{fig:rate_sweep} evaluates the echo SINR against the user rate threshold $R_{k}^{\min}$ for both the MA and FPA architectures, across $N\in\{1,2,4\}$ Rx-BSs, under no-jamming and jamming. The results show that MAs are more resilient to increasingly stringent rate constraints, both in terms of sensing performance and the range of feasible operating points. At $R_{k}^{\min}=0.5$~bps/Hz, jamming causes only a negligible sensing loss of $0.015$~dB for the proposed MA architecture across all Rx-BS configurations. In contrast, the corresponding FPA architecture experiences losses of $3.8$~dB, $6.4$~dB, and $7.2$~dB for $N=4$, $N=2$, and $N=1$, respectively. The single-Rx-BS FPA case falls to a negative echo SINR of $-2$~dB. As the rate threshold is tightened, a clear feasibility advantage is observed. Under jamming, the MA system remains feasible up to $R_{k}^{\min}=3.5$~bps/Hz for all configurations, only becoming infeasible at $4.0$~bps/Hz. However, the FPA system loses feasibility considerably earlier under jamming, especially as the number of receivers is less.  With $N=4$, the FPA system remains feasible under jamming up to $R_{k}^{\min}=3$~bps/Hz. With $N=2$, this drops further to around $2$~bps/Hz, and with $N=1$ the FPA system is already compromised at low user rates. These results demonstrate that the additional spatial degrees of freedom introduced by MAs provide a wider feasibility region under stringent communication and adversarial sensing conditions, unlike FPAs.

\subsubsection{Evaluating Echo SINR versus Jammer Power for Different Numbers of Cooperating Receivers} 
\begin{figure}[htbp]
  \centering
  \includegraphics[width=0.8\linewidth]{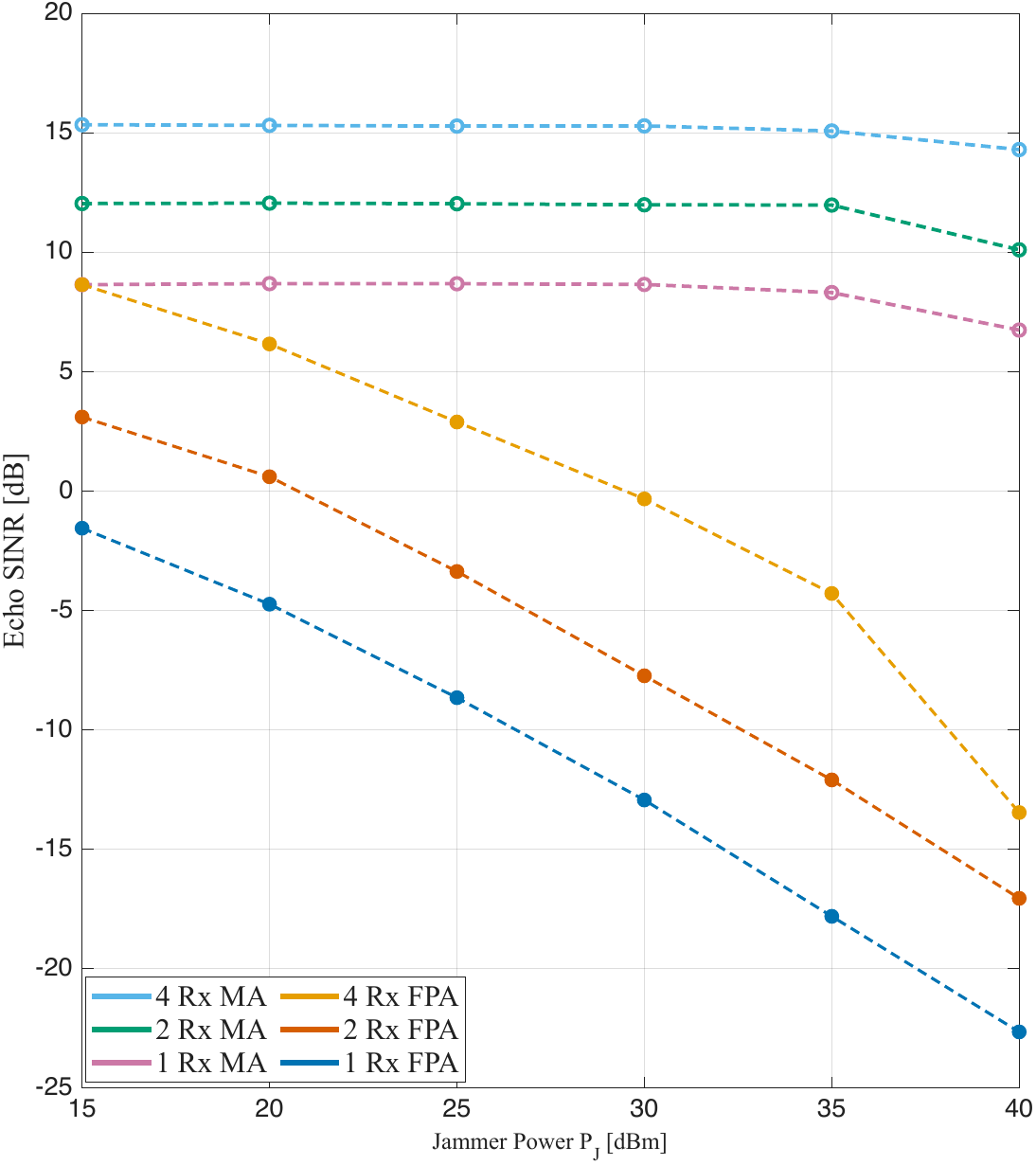}
  \caption{Echo SINR versus the jammer power for a QoS threshold of $R_k^{\min}=0.2$~bps/Hz for different numbers of cooperating receivers.}
  \label{fig:pj_sweep}
\end{figure}

Fig.~\ref{fig:pj_sweep} evaluates the echo SINR against the jammer transmit power $P_J$ for both the MA and FPA architectures, across all receiver configurations, under perfect jammer CSI. To isolate the effect of jammer power on sensing performance from the communication side of the system, we set the user rate threshold to a loose value of $R_k^{\min}=0.2$~bps/Hz. Since the jammer primarily targets the sensing return paths, the communication constraints are intentionally relaxed to highlight the impact of jammer power on sensing performance. A low $R_k^{\min}$ ensures that the QoS constraint remains satisfied regardless of $P_J$, so that any variation in echo SINR observed can be attributed to the receiver architecture and antenna configuration rather than to user-rate infeasibility.

The results reveal a clear contrast in the robustness of the two architectures as the jammer power increases. The FPA system degrades almost linearly with $P_J$. With 4 receivers, the system loses around $22$~dB in echo SINR as $P_J$ increases from $15$ to $40$~dBm. The MA system, in contrast, remains stable across the same range, the 4 receivers lose only $1.9$~dB. This indicates that, when perfect jammer CSI is available,, the spatial degrees of freedom provided by antenna mobility allow the system to continuously reposition its antenna elements and suppress jammer-induced interference as the jammer grows stronger. These results confirm that the benefit of MAs extends beyond a sensing gain, but also provides a jamming-resilience mechanism even when the adversary is very powerful.

\subsubsection{Evaluating Echo SINR versus Number of MAs for a Single Receiver Configuration} 
\begin{figure}[htbp]
  \centering
  \includegraphics[width=0.8\linewidth]{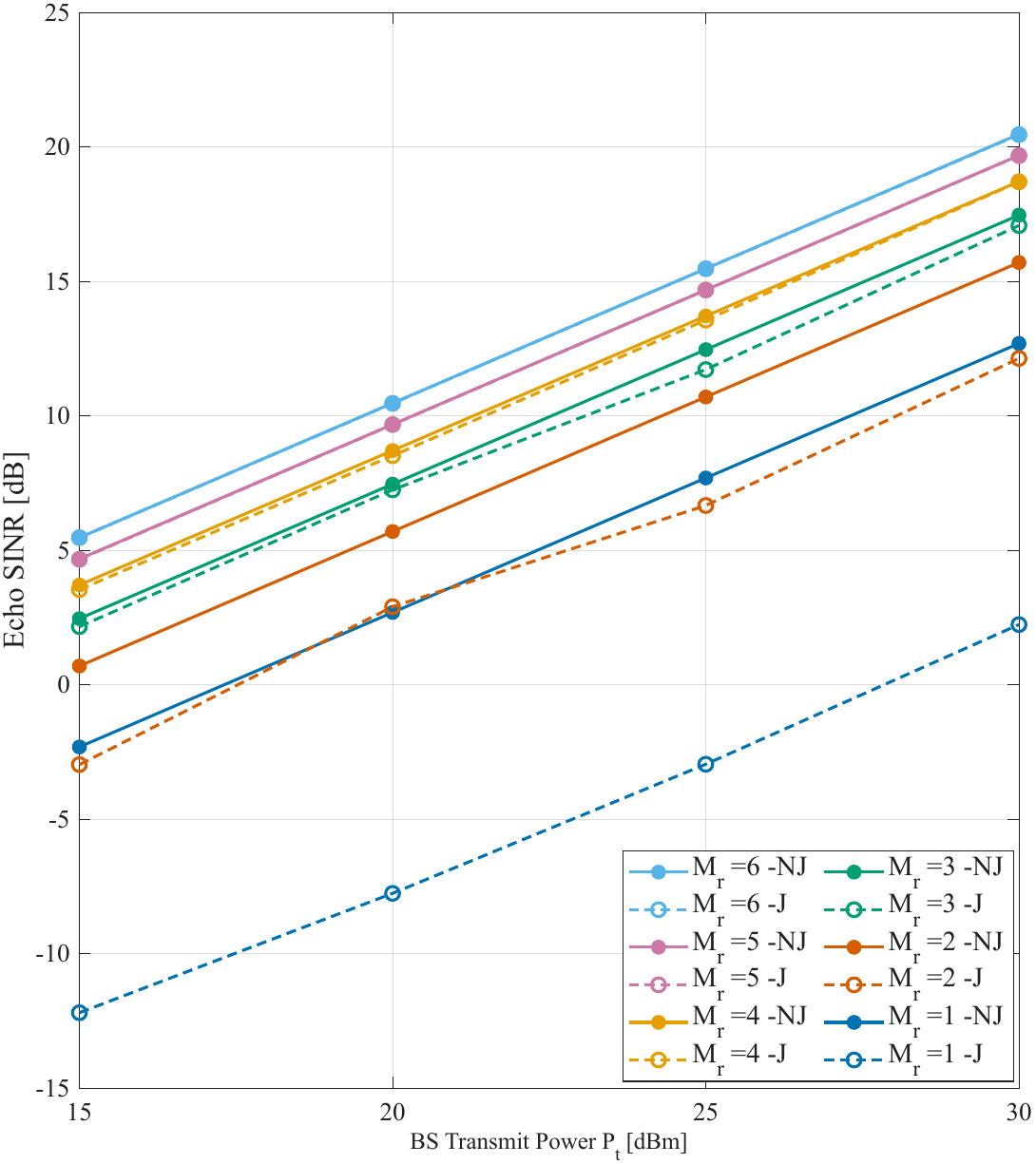}
\caption{Echo SINR versus BS transmit power for different numbers of movable antennas per one receiver base station under jamming and no-jamming conditions.}
  \label{fig:antenna_sweep}
\end{figure}

Fig.~\ref{fig:antenna_sweep} shows the echo SINR versus the transmit power $P_t$ for the single-Rx configuration with a varying number of receive MAs, $M_r\in\{1,\ldots,6\}$, under both jamming (P-CSI) and no-jamming conditions. At $P_t=20$~dBm, with a single receive antenna ($M_r=1$), the jammer is able to degrade the echo SINR by approximately $10$~dB, effectively disabling the sensing link. As $M_r$ increases, this degradation diminishes. By $M_r=4$, the system achieves approximately $99\%$ of the no-jamming performance, while for $M_r=6$ the jamming and no-jamming curves become almost identical. This trend is also reflected in the performance gain, increasing $M_r$ from $1$ to $6$ provides a $7.8$~dB gain in the absence of jamming, compared with an $18$~dB gain under jamming which shows that additional receive antennas primarily enhance jamming resilience while also improving sensing performance. This makes the number of receive MAs an effective means to mitigate sensing-directed jamming. In our system model, most of the achievable benefit is already achieved with $M_r=4$, which offers an attractive balance between performance and hardware cost.

\section{Conclusion}
This paper investigated a jamming-aware multistatic ISAC framework with MAs operating under practical challenges including clutter, imperfect CSI, and sensing-directed jamming. The proposed architecture combines multistatic sensing diversity with antenna-position adaptability to improve sensing robustness in adversarial environments. Simulation results demonstrated that the MA-based framework significantly outperforms conventional FPA architectures in terms of echo SINR and anti-jamming robustness, achieving up to $2.23\times$ higher echo SINR than the FPA baseline and retaining up to $99\%$ of its no-jamming sensing performance under severe jamming, while maintaining reliable communication performance under QoS constraints. The results further showed that MAs substantially reduce the sensitivity of the sensing function to severe jamming, even under limited receive-side resources, such as a small number of cooperating Rx-BSs or receive antennas. In addition, a gradient-based meta-learning based solution was proposed as a scalable alternative to conventional numerical solvers, achieving close-to-optimal sensing performance (up to $91.5\%$ of the optimal) while reducing the optimization runtime by up to $7\times$. Overall, the results demonstrate the potential performance gains of MA-enhanced multistatic ISAC as a robust and adaptive sensing architecture for future 6G wireless networks operating in dynamic and adversarial environments.

\bibliographystyle{IEEEtran}
\bibliography{references}

\end{document}